\documentclass[trackchanges, twocolumn]{aastex701}

\newcommand\bb[1]{\mbox{\boldmath{$#1$}}}
\usepackage{amsmath}
\usepackage{float}
\usepackage{placeins}

\begin{document}
\title{Powering Sgr A* Infrared and X-ray Flares with Trans-relativistic Plasma Turbulence}

\author[orcid=0000-0001-9073-8591]{Evgeny A. Gorbunov}
\affiliation{Kavli Institute for Particle Astrophysics and Cosmology, Stanford University, Stanford, CA 94305, USA}
\affiliation{Institute for Research in Electronics and Applied Physics, University of Maryland, College Park, MD 20742, USA}
\email[show]{ggorbs@stanford.edu}  

\author[orcid=0009-0003-1798-8406]{Hayley West}
\affiliation{Department of Physics and Astronomy, University of Iowa, Iowa City, IA 52242, USA}
\email{[hayley-west@uiowa.edu]}

\author[orcid=0000-0001-9725-5509]{Amelia M. Hankla} 
\altaffiliation{NASA Hubble Einstein Fellow}
\affiliation{Department of Astrophysical Sciences, Princeton University, Princeton, NJ 08544, USA}
\affiliation{Department of Astronomy, University of Maryland, College Park, MD 20742, USA}
\email{lia.hankla.astro@gmail.com}

\author[orcid=0009-0001-1040-4784,gname=Braden, sname=Seefeldt-Gail]{Braden Seefeldt-Gail}
\affiliation{Canadian Institute for Theoretical Astrophysics, University of Toronto, 60 St. George Street, Toronto, ON M5S 3H8, Canada}
\affiliation{David A. Dunlap Department of Astronomy and Astrophysics, University of Toronto, 50 St. George Street, Toronto ON, M5S 3H4, Canada}
\affiliation{Dunlap Institute for Astronomy and Astrophysics, University of Toronto, 50 St. George Street, Toronto ON, M5S 3H4, Canada}
\email{braden.gail@mail.utoronto.ca}

\author[orcid=0000-0001-7801-0362]{Alexander Philippov}
\affiliation{Kavli Institute for Particle Astrophysics and Cosmology, Stanford University, Stanford, CA 94305, USA}
\affiliation{Department of Physics, University of Maryland, College Park, MD 20742, USA}
\email{email@email.com}

\author[orcid=0000-0002-9156-2249,gname=Sebastiano, sname=von Fellenberg]{Sebastiano Daniel von Fellenberg} 
\affiliation{Canadian Institute for Theoretical Astrophysics, University of Toronto, 60 St. George Street, Toronto, ON M5S 3H8, Canada}
\affiliation{Max-Planck-Institut für Extraterrestrische Physik, Gießenbachstraße 1
D-85748 Garching, Germany}
\email{sefe@mpe.mpg.de}

\author[0000-0002-0947-569X]{Sophia Sanchez-Maes}
\affiliation{Klipsch School of Electrical and Computer Engineering, New Mexico State University, Las Cruces, NM 88001, USA}
\affiliation{Institute for Research in Electronics and Applied Physics, University of Maryland, College Park, MD 20742, USA}
\email{fakeemail6@google.com}

\author[orcid=0000-0002-7301-3908,gname=Bart, sname=Ripperda]{Bart Ripperda} 
\affiliation{Canadian Institute for Theoretical Astrophysics, University of Toronto, 60 St. George Street, Toronto, ON M5S 3H8, Canada}
\affiliation{David A. Dunlap Department of Astronomy and Astrophysics, University of Toronto, 50 St. George Street, Toronto ON, M5S 3H4, Canada}
\affiliation{Department of Physics, University of Toronto, 60 St. George Street, Toronto, ON M5S 1A7, Canada}
\email{ripperda@cita.utoronto.ca}


\newcommand{\EG}[1]{{\color{cyan}[EG:#1]}}

\begin{abstract}
Flares from Sgr~A* were proposed to be powered by orbiting magnetized flux tubes ejected from the black hole's magnetosphere. We investigate whether turbulence within these structures can produce the observed infrared and X-ray emission. Motivated by conditions inferred for flux tubes in a magnetically arrested disk (MAD), we study turbulence with magnetic fluctuation amplitudes comparable to the mean field strength and ion magnetizations in the range $\sigma_i \sim 0.1$--$10$. If electrons are energized at the rate expected in trans-relativistic turbulence, synchrotron cooling should limit their energies to values well below those required for X-ray emission. Yet our large two-dimensional particle-in-cell simulations of driven, synchrotron-cooled ion--electron turbulence show that a substantial fraction of electrons exceed the predicted maximum energy and reach the synchrotron burn-off limit. These electrons gain energy in intermittent episodes at acceleration rates approaching the Bohm limit. Our largest three-dimensional simulations confirm that electrons also reach the burn-off limit in three dimensions. Using the simulated electron distribution functions, we construct a simple synchrotron emission model that relates the ratio of X-ray to near-infrared (NIR) luminosity to the magnetization and magnetic field strength of the flux tube. For the 2019 flare observed simultaneously by GRAVITY, Chandra, and NuSTAR, the model requires an ion magnetization of $\sigma_i \approx 2$ at a magnetic field strength of $B \approx 30\,\mathrm{G}$. Large-amplitude turbulence in orbiting flux tubes thus provides a viable mechanism for simultaneous NIR and X-ray flares from Sgr~A*.

\end{abstract}



\section{Introduction} 
Sagittarius A* (Sgr A*) hosts a radiatively inefficient, low-luminosity accretion flow \citep{Yuan_2014}, with a quiescent X-ray luminosity of $\sim 10^{33}~\rm{erg/s}$ \citep{Baganoff_2003_quiescence} and a baseline near-infrared (NIR) luminosity of $\sim 10^{34}~\rm{erg/s}$ \citep{Gravity_2020}. The quiescent emission from Sgr A* is disrupted by flaring activity, during which the infrared (IR) and X-ray luminosities can increase by factors of $\sim10$--$100$ \citep{Baganoff2001_flares,Porquet_2003,Marrone_2008,Haggard_2019}. Bright near-infrared flares from Sgr~A* are observed several times per day and typically last about an hour, while X-ray flares are detected roughly once per day and typically last several tens of minutes \citep{Neilsen_2013}. The IR emission during these flares is commonly attributed to synchrotron radiation from a transient population of nonthermal electrons spanning a broad energy distribution \citep{Ozel_2000,Dodds-Eden_2009,Fellenberg2025,Michail_2026}. The close temporal association between X-ray and IR flares suggests a common origin: X-ray flares are accompanied by IR counterparts, whereas IR flares do not necessarily exhibit detectable X-ray emission \citep{Eckart_2004,Boyce_2019,Dodds-Eden_2009,Witzel_2012}. More recently, astrometric observations with the GRAVITY instrument have linked several IR flares to compact, polarized emission features consistent with hot spots orbiting Sgr A* at distances of a few gravitational radii \citep{gravity_2018,gravity_2023}.

General relativistic magnetohydrodynamic (GRMHD) simulations have linked the formation of hotspots to episodic eruptions of magnetic flux from the black hole \citep{Igumenshchev_2008,Dexter_2020,Porth_2021,Ripperda_2022}, driven by magnetic reconnection in the current sheet near the event horizon \citep{Ripperda_2020,Ripperda_2022}. These eruptions can produce nonthermal particle distributions capable of powering high-energy emission \citep{Ripperda_2022,Hakobyan_2023,Hakobyan_2025} and eject underdense, magnetized flux tubes containing hot plasma into the surrounding, denser and cooler accretion flow. The flux tubes can subsequently orbit the black hole, providing a possible physical origin for the compact hotspots inferred from IR observations. Their interface with the accretion flow can become unstable to the Rayleigh--Taylor instability (RTI), triggering secondary magnetic reconnection and particle acceleration that can produce nonthermal IR emission \citep{Zhdankin_2023}. RTI-driven turbulence may provide an additional channel for particle acceleration, potentially extending the particle distribution to energies sufficient to produce X-ray emission. Although magnetized turbulence has been proposed as an efficient mechanism for particle acceleration in a variety of astrophysical environments \citep[e.g.,][]{Fermi_1949,Petrosian_2012,Lemoine_2019}, its role in producing the IR and X-ray emission associated with Sgr A* flares remains largely unexplored. Previous studies of radiative turbulence have primarily examined the effects of inverse Compton (IC) cooling \citep[e.g.,][]{Zhdankin_2020,Zhdankin_2021}, considered decaying turbulence with synchrotron cooling in parameter regimes that are not directly applicable to Sgr~A* \citep{Comisso_2021}, or focused on pair plasmas \citep{Lemoine_2025}.

In this Letter, we conduct the first driven, ion-electron particle-in-cell (PIC) simulations with synchrotron cooling that achieve a statistical stead-state, to investigate whether turbulence can power flares under conditions relevant to orbiting flux tubes. Conducting the largest 2D PIC simulations of steady-state synchrotron-cooled turbulence to date, we show that, in the parameter regime relevant to Sgr A* hotspots, electrons can undergo rapid acceleration at rates significantly exceeding the mean acceleration rate in localized regions of low magnetic field and strong magnetic-field gradients. In this scenario, electrons can reach energies high enough to emit X-rays, providing a potential mechanism for powering multi-wavelength flares. 

\section{Sgr A* flares parameter space}\label{sec:parameetrspace}

We begin by characterizing the regime of radiative turbulence within the hotspots and estimating the characteristic timescales and energy scales governing particle acceleration. These scales quantify the turbulent environment near Sgr A* and provide the physical basis for our choice of simulation parameters.
\subsection{Energy scales in radiatively cooled turbulence}\label{sec:energy_scales}
In magnetized ion–electron turbulence, an energetic electron with kinetic energy $E \gtrsim (\sigma_e-1)m_ec^2$, where $\sigma_e = B^2/(4\pi n_e m_e c^2)$ is the electron magnetization, $B$ is the magnetic field strength, $n_e$ is the electron number density, $m_e$ is the electron mass, and $c$ is the speed of light, undergoes stochastic acceleration on a characteristic timescale \citep{Lemoine_2019,Comisso_2024,Gorbunov_2025}

\begin{equation}
    t_{\rm acc} \sim \frac{3}{\sigma_i}\frac{L}{c},
    \label{eq:t_acc}
\end{equation}
where $L$ is the characteristic size of the acceleration region, and $\sigma_i=B^2/(4\pi n_i m_i c^2)$ is the ion magnetization, with the ion number density given by $n_i=n_e$ and ion mass $m_i$. Conversely, synchrotron cooling decelerates the particles on a characteristic cooling timescale
\begin{equation}
t_{\rm cool} = \frac{1}{l_B\gamma}\frac{L}{c},
\label{eq:t_cool}
\end{equation}
where $\gamma$ is the electron Lorentz factor, $l_B = \sigma_{\rm T}B^2L/(8\pi m_e c^2)$ is the magnetic compactness, and $\sigma_{\rm T}$ is the Thomson cross section. As can be seen from Eqs.~\eqref{eq:t_acc} and \eqref{eq:t_cool}, particles in turbulence are accelerated at a mean rate that is nearly independent of their energy \citep{Comisso_2018,Wong_2020,Gorbunov_2025,Lemoine_2025_eff}, in contrast to the radiative cooling rate, which increases with the particle Lorentz factor. This difference alone can significantly limit the maximum energies that radiating particles can attain through turbulent energization.\footnote{Previous PIC simulations with IC cooling \citep{Zhdankin_2020,Zhdankin_2021} have even found no significant nonthermal component developing in the electron distribution function.} By equating the cooling and acceleration timescales, $t_{\rm cool}=t_{\rm acc}$, we obtain 
\begin{equation}
    \gamma_{\rm max} = \frac{\sigma_i}{3l_B},
    \label{eq:gamma_max}
\end{equation}
which represents the maximum Lorentz factor an electron can attain through turbulent energization. Above the corresponding energy, $E=(\gamma_{\rm max}-1)m_e c^2$, synchrotron cooling losses become too rapid to be compensated by stochastic acceleration.

In the absence of cooling, the electron energy is limited only by the system size $L$. The maximum Lorentz factor is set by the Hillas limit,
\begin{equation}
\gamma_{e,\rm Hillas} = \frac{eBL}{m_e c^2},
\label{eq:gamma_hillas}
\end{equation}
where $e$ is the magnitude of the electron charge. An electron reaches this limit when its gyroradius, $\rho_e = \gamma m_e c^2/(eB)$, becomes comparable to $L$. The synchrotron burn-off limit, $\gamma_{\rm rad}$, is reached when the cooling time becomes comparable to the electron gyration time $\rho_e/c$, yielding $\gamma_{\rm rad} = (eBL/{m_e c^2 l_B})^{1/2}$. Using Eq.~\eqref{eq:gamma_hillas} and expressing $l_B = \sigma_i/(3\gamma_{\rm max})$, we obtain
\begin{equation}
\gamma_{\rm rad}
= \left(\frac{3}{\sigma_i}\gamma_{\rm max}\gamma_{e,\rm Hillas}\right)^{1/2}.
\label{eq:gamma_rad}
\end{equation}

The maximum energy that an electron can attain is determined by the relative magnitudes of the characteristic Lorentz factors defined by Eqs.~\eqref{eq:gamma_max}--\eqref{eq:gamma_rad}, with the limiting Lorentz factor given by $\gamma = \min(\gamma_{\rm max},\gamma_{\rm rad},\gamma_{e,\rm Hillas})$. It is important to note, however, that Eq.~\eqref{eq:gamma_max} does not account for pitch-angle anisotropy. For example, in the regime $\sigma_e \lesssim \gamma_{\rm rad}<\gamma_{\rm max}$, acceleration at small pitch angles can allow particles to reach Lorentz factors approaching $\gamma_{\rm rad}$ \citep{Comisso_2021}.\footnote{Note that the definition of $\gamma_{\rm rad}$ adopted in \citet{Comisso_2021}, which corresponds to the synchrotron burn-off limit for particle acceleration in X-points within reconnection layers, differs from the definition used here by a factor of $\sqrt{\beta_{\rm rec}}$, with reconnection rate $\beta_{\rm rec}=0.1$.} 
As follows from Eq.~\eqref{eq:gamma_rad}, the condition $\gamma_{\rm rad}/\gamma_{\rm max}<1$ requires $\sigma_i>3(\gamma_{e,{\rm Hillas}}/\gamma_{\rm rad})$. As we show in the next section, for flux tubes in Sgr A* accretion flows, $\gamma_{e,{\rm Hillas}}/\gamma_{\rm rad}\gtrsim2000$. Thus, satisfying $\gamma_{\rm rad}<\gamma_{\rm max}$ requires $\sigma_i\gtrsim7000$.  It renders the turbulence incapable of accelerating particles to energies high enough to power X-rays in flux tubes, where the ion magnetization is expected to be $\sigma_i\sim1$ (see B.~Seefeldt-Gail, in prep.).

The characteristic Lorentz factors defined by Eqs.~\eqref{eq:gamma_max}, \eqref{eq:gamma_hillas}, and \eqref{eq:gamma_rad} are determined by the physical properties of the system, including the magnetic-field strength $B$, system size $L$, and ion magnetization $\sigma_i$. We discuss these properties in the context of the hotspots near Sgr~A* in the next section.
  
\subsection{Parameters of orbiting flux tubes around Sgr~A* in simulations}
\begin{figure*}[htb!]
    \centering
    \includegraphics[width=0.9\linewidth]{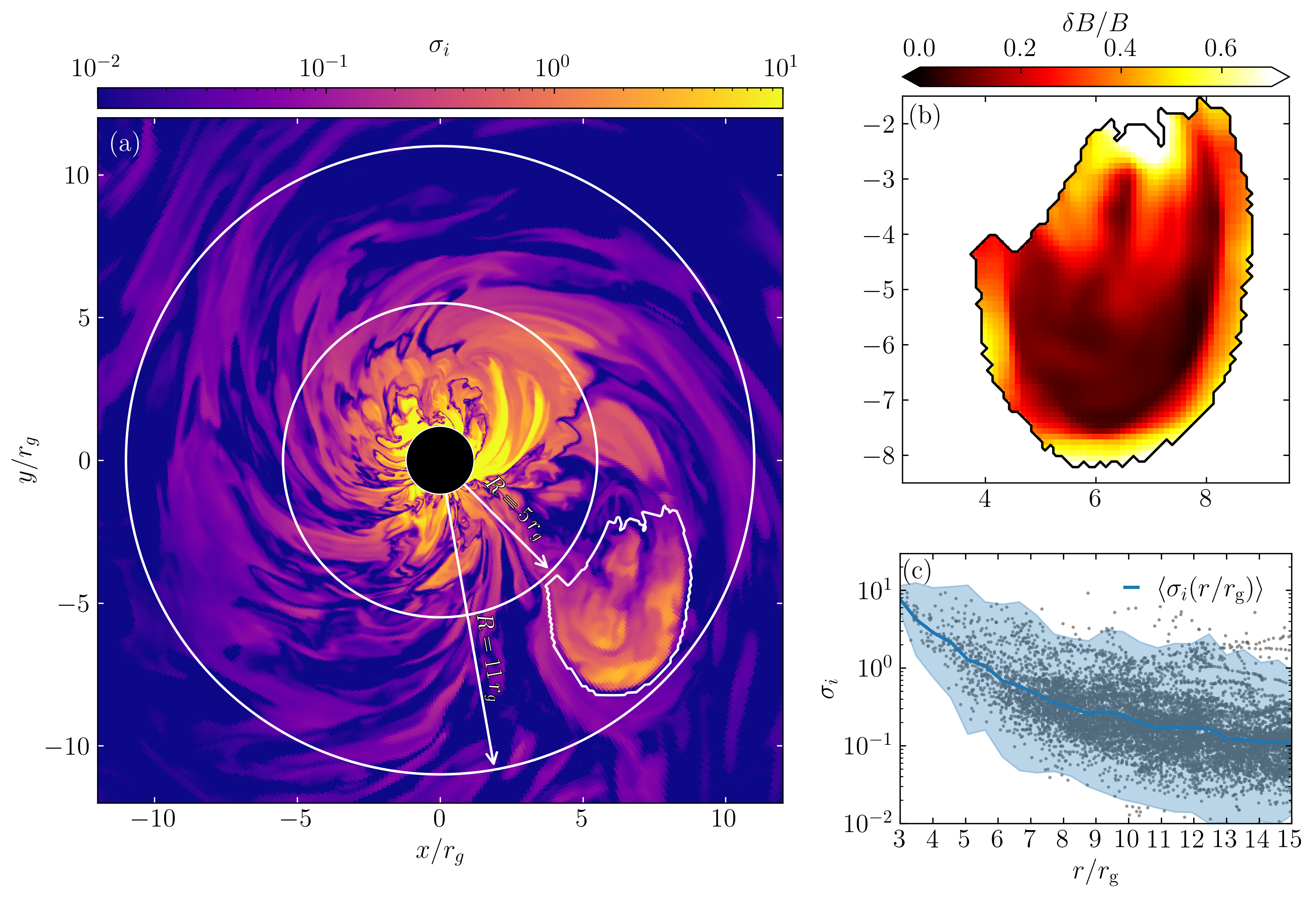}
    \caption{Flux tube properties derived from the GRMHD simulation. (a) Mid-plane magnetization of the accretion disk, with the detected flux tube outlined by a white contour. (b) The root-mean-square deviation of the magnetic field, normalized by the local guide field, $\delta B/B_0$ (see text), inside the flux tube. (c) Magnetization $\sigma_i$ inside flux tubes at different distances $r/r_{\rm g}$ (shown as gray dots) from the black hole, for an ensemble of flux tubes obtained from the simulations of B.~Seefeldt-Gail et al. (in prep). The dark blue line shows the mean magnetization $\langle\sigma_i(r/r_{\rm g})\rangle$ as a function of distance. The shaded blue region shows $\langle\sigma_i\rangle\pm\Delta\sigma_i$, where $\Delta\sigma_i$ represents a three-standard-deviation interval around the mean value $\langle\sigma_i\rangle$. The data reveal the development of turbulence within the flux tubes at moderately high ion magnetization, suggesting that it may provide an effective mechanism for particle acceleration.}
    \label{fig:flux_tubes_evol}
\end{figure*}

Flux tubes are formed by magnetic eruptions near the event horizon \citep{Ripperda_2020,Ripperda_2022}. During an eruption, magnetic reconnection converts the strong toroidal magnetic field in the jet into a vertical field, producing flux tubes filled with heated plasma \citep[e.g.,][]{Ripperda_2022}. These flux tubes are expelled into the accretion disk, forming hot spots that orbit the black hole. As a flux tube orbits, the RTI develops at the interface between the tube and the disk, leading to turbulence and the dissipation of magnetic energy \citep{Zhdankin_2023}. In an RTI-unstable flux tube, the vertical field serves as a guide field, and the disk's toroidal field, which plunges through the tube, provides the fluctuating component. Non-thermal particle acceleration is more efficient in highly magnetized plasmas with $\sigma_i \gtrsim 1$ \citep[e.g.,][]{Zhdankin_2017,Comisso_2019,Zhdankin_2022,Gorbunov_2025} and in turbulence with magnetic field fluctuations $\delta B$ comparable to the guide field $B_0$, i.e., $\delta B/B_0 \approx 1$ \citep[e.g.,][]{Vega_2024,Boldyrev_2026}. 

To quantify the magnetization and the relative amplitude of turbulent magnetic field fluctuations, $\delta B/B_0$, we analyze several flux tubes in the simulations of MAD flows and measure the mean magnetization and the amplitude of the magnetic field fluctuations in each tube (see Seefeldt-Gail, in prep., for details). Figure~\ref{fig:flux_tubes_evol}(a) shows a map of the plasma magnetization $\sigma_i$ in the equatorial plane, highlighting one such flux tube, outlined in white. It spans $5r_g<r<11r_g$, within the bounds of the orbital radius of flares detected by GRAVITY, and has a higher magnetization than the surrounding accretion flow at the same radii, reaching $\sigma_i\approx3$. For the same flux tube, we measure the relative amplitude of turbulent magnetic field fluctuations, $\delta B/B_0$.\footnote{We compute this ratio by convolving the magnetic field with a uniform $7^3$-cell kernel to obtain the local guide field; $\delta B$ at each grid point is the RMS deviation of the field from this local mean over the kernel centered on that point.} The resulting distribution is shown in Fig.~\ref{fig:flux_tubes_evol}(b). Consistent with the picture described above, the fluctuations are strongest at the flux tube's interface, where they reach $\delta B/B_0\sim1$, and along the edge where reconnection ejects plasma into the tube. These regions may therefore be particularly efficient sites for non-thermal electron acceleration.

We also measure the volume-averaged $\sigma_i$ of flux tubes at different distances from the black hole. Figure~\ref{fig:flux_tubes_evol}(c) shows individual measurements as gray dots and the mean magnetization across flux tubes, $\langle\sigma_i(r/r_g)\rangle$, as a blue line. The mean magnetization decreases with distance, from $\langle\sigma_i\rangle\approx10$ at $r/r_g=3$ to $\langle\sigma_i\rangle\approx0.1$ at $r/r_g=15$. Our model of turbulent particle acceleration applies throughout this radial range. 

Using these data, we can determine the radiative turbulence regime by constructing the hierarchy of energy scales defined in Sec.~\ref{sec:energy_scales}. Adopting a representative ion magnetization of $\sigma_i\approx0.5$ within an orbiting flux tube, the electron magnetization $\sigma_e=(m_i/m_e)\sigma_i$ is
\begin{equation}
    \sigma_e = 918\left(\frac{\sigma_i}{0.5}\right).\label{eq:sigma}
\end{equation}

For a hot spot with a typical size $L=5r_g$ and a typical magnetic field strength of $B=30~{\rm G}$ \citep[e.g.,][]{Fellenberg2025}, the magnetic compactness is
\begin{equation}
    l_B \approx 9\times10^{-5}\left(\frac{B}{30~{\rm G}}\right)^2\left(\frac{L}{5r_g}\right),
\end{equation}
and the maximum electron Lorentz factor is
\begin{equation}
    \gamma_{\rm max}\approx1.8\times10^3\left(\frac{\sigma_i}{0.5}\right)\left(\frac{L}{5r_g}\right)^{-1}\left(\frac{B}{30~{\rm G}}\right)^{-2}.\label{eq:gm_max_scaling}
\end{equation}
The ratio of $\gamma_{\rm max}$ to $\sigma_e$ is therefore
\begin{equation}
    \frac{\gamma_{\rm max}}{\sigma_e}\approx2\left(\frac{L}{5r_g}\right)^{-1}\left(\frac{B}{30~{\rm G}}\right)^{-2}. \label{eq:gm_max_to_sigma}
\end{equation}
The radiation burn-off limit is
\begin{equation}
    \gamma_{\rm rad}\approx2.5\times10^7\left(\frac{B}{30~{\rm G}}\right)^{-1/2},
\end{equation}
which is independent of the system size $L$. Its ratio to $\gamma_{\rm max}$ is
\begin{equation}
    \frac{\gamma_{\rm rad}}{\gamma_{\rm max}}\approx1.4\times10^4\left(\frac{\sigma_i}{0.5}\right)^{-1}\left(\frac{B}{30~{\rm G}}\right)^{3/2}\left(\frac{L}{5r_g}\right).\label{eq:gm_rad_to_gm_max}
\end{equation}
Finally, the electron Hillas limit is
\begin{equation}
    \gamma_{e,\rm Hillas}\approx5.6\times10^{10}
    \left(\frac{B}{30~{\rm G}}\right)\left(\frac{L}{5r_g}\right),
\end{equation}
giving
\begin{equation}
    \frac{\gamma_{e,\rm Hillas}}{\gamma_{\rm rad}}\approx2.3\times10^3\left(\frac{B}{30~{\rm G}}\right)^{3/2}\left(\frac{L}{5r_g}\right).
\end{equation}
For any physically relevant set of flow parameters, the energy scales satisfy the following hierarchy:
\begin{equation}
    \sigma_e\lesssim\gamma_{\rm max}\ll\gamma_{\rm rad}\ll\gamma_{e,\rm Hillas}. \label{eq:scaling}
\end{equation}

\subsection{Emission powered by radiatively cooled turbulence in Sgr A* hotspots}

We now assess whether magnetized turbulence in hotspots can accelerate the electrons responsible for flares. Electrons are rapidly accelerated to $\gamma\sim\sigma_e\sim 10^3$ in current sheets embedded in the turbulence, readily producing a population of infrared-emitting electrons \citep{Zhdankin_2023}. Reaching higher energies, $\gamma>\sigma_e$, requires further acceleration by turbulence. To determine whether this process can power X-ray flares, we estimate the Lorentz factor required to emit photons with energy $\varepsilon_{\rm X-ray}$.\footnote{Using $\varepsilon_{\rm X-ray} = (0.29\cdot 3/2)\gamma^2_{\rm X-ray}\hbar e B/(m_e c)$.} This is approximately $\gamma_{\rm X-ray} \approx [2\varepsilon_{\rm X-ray}m_ec/(e\hbar B)]^{1/2}$. For the fiducial parameters adopted in the previous section, this gives
\begin{equation}
 \gamma_{\rm X-ray} = 8\times10^4\left(\frac{\varepsilon_{\rm X-ray}}{1~{\rm keV}}\right)^{1/2} \left(\frac{B}{30~{\rm G}}\right)^{-1/2}. \label{eq:gm_xray}
\end{equation}
The energy scaling in Eq.~\eqref{eq:scaling} implies that turbulence in orbiting flux tubes can power X-ray flares if $\gamma_{\rm X-ray}\le\gamma_{\rm max}$, or, equivalently, if $t_{\rm acc}/t_{\rm cool}(\gamma_{\rm X-ray})\le1$. If this ratio exceeds unity, turbulent acceleration cannot sustain a population of X-ray-emitting electrons. The ability of turbulence to power X-ray flares therefore depends on the flux-tube magnetization, $\sigma_i$, and magnetic field strength, $B$, through the ratio
\begin{equation}
    \frac{t_{\rm acc}}{t_{\rm cool}} = \frac{3\sigma_{\rm T}LB^2\gamma_{\rm X-ray}}{8\pi\sigma_im_ec^2}.\label{eq:t_ratio}
\end{equation}

\begin{figure}[tb]
    \centering
    \includegraphics[width=0.9\linewidth]{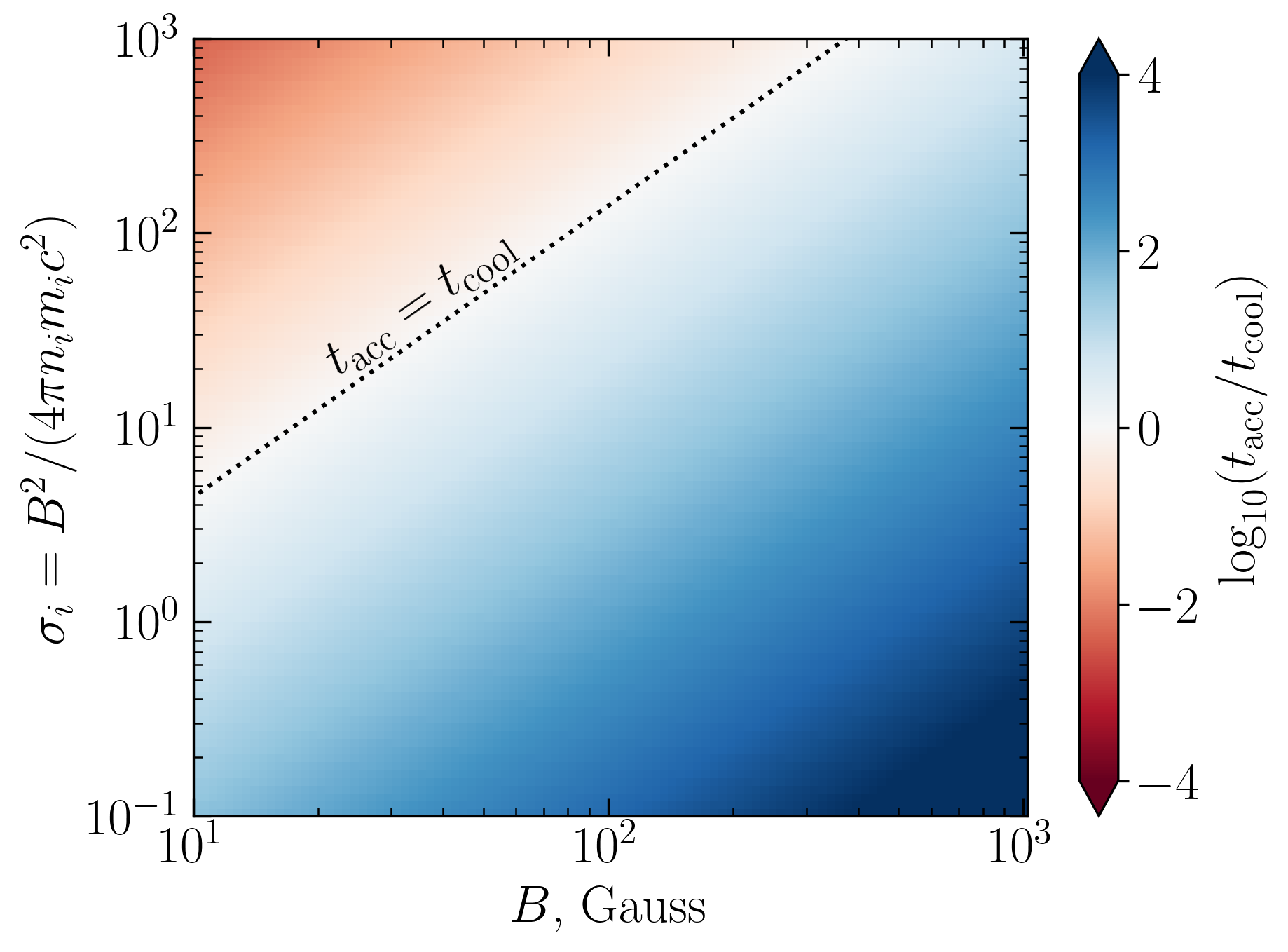}
    \caption{Ratio of the mean acceleration time $t_{\rm acc}$ to the cooling time of electrons emitting at 1 keV, $t_{\rm cool}$, as a function of magnetic field strength, $B$, and ion magnetization, $\sigma_i$, computed for radiative turbulence in a region of size $5r_g$ near Sgr A* (see Eq.~\eqref{eq:t_ratio_fiducial}). The dotted line marks $t_{\rm acc}=t_{\rm cool}$. For the magnetization values inferred for flux tubes in our GRMHD simulations, the mean electron acceleration time is longer than the cooling time. Electrons can therefore reach X-ray-emitting energies only if their individual acceleration rates exceed $1/t_{\rm cool}$.}
    \label{fig:diagram}
\end{figure}

Figure~\ref{fig:diagram} shows this ratio as a function of $B$ and $\sigma_i$ for $\varepsilon_{\rm X-ray}=1~{\rm keV}$. For typical flux-tube magnetizations, $\sigma_i=0.1$--$1$, the condition $t_{\rm acc}/t_{\rm cool}<1$, indicated in red, is not satisfied over the range of magnetic field strengths shown. For the fiducial parameters, the ratio is
\begin{equation}
    \frac{t_{\rm acc}}{t_{\rm cool}} \approx 45\left(\frac{L}{5 ~r_g}\right)\left(\frac{\sigma_i}{0.5}\right)^{-1}\left(\frac{B}{30~{\rm G}}\right)^{3/2}\left(\frac{\varepsilon_{\rm X-ray}}{1~{\rm keV}}\right)^{1/2},\label{eq:t_ratio_fiducial}
\end{equation}
and increases further for stronger magnetic fields, $B\sim40$--$70~{\rm G}$, reported during flares by \citet{Fellenberg2025}. Taken at face value, this estimate suggests that turbulent acceleration in orbiting flux tubes is too slow to power X-ray flares.

However, driven simulations of turbulence in pair plasmas by \citet{Lemoine_2025} have shown that particles can undergo intermittent acceleration at rates $\nu_{\rm acc}$ substantially exceeding the mean rate defined by Eq.~\eqref{eq:t_acc}. In the following sections, we demonstrate that such events occur frequently under conditions appropriate for flux tubes, enabling turbulence in the radiative regime described by Eq.~\eqref{eq:scaling} to produce X-ray photons even when $\gamma_{\rm X-ray}>\gamma_{\rm max}$.

\section{Methods} \label{sec:methods}
Local PIC simulations of turbulence typically adopt one of two approaches: decaying turbulence, in which an initial large-scale magnetic field perturbation evolves into a transient turbulent state \citep[e.g.,][]{Comisso_2018}, or driven turbulence, in which external forcing continuously drives magnetic field perturbations throughout the simulation \citep[e.g.,][]{Zhdankin_2017}. Flux tubes typically span a few $r_g$, while the light-crossing time of the region hosting high-amplitude turbulence within a flux tube is comparable to $r_g/c\approx21~{\rm s}$, much shorter than either the flux tube orbital period or the observed flare duration \citep{gravity_2018,gravity_2023}. This separation of timescales motivates the driven setup described below for local simulations of turbulence within flux tubes.

Our simulations are performed using the PIC code Entity \citep{Hakobyan_2026}. We consider a collisionless ion-electron plasma, with particle charges $q_i=-q_e=q$, an ion-to-electron mass ratio of $m_i/m_e=100$, and equal number densities, $n_i=n_e=n_0/2$, in a 2D square periodic domain of size $L_x=L_y=L$. An initial background magnetic guide field, $\bb{B}_0=\{0,0,B_0\}$, threads the simulation domain. To study the electron acceleration in 3D turbulence, we also conducted two additional runs employing limited scale separation to reduce the computational cost, with the results reported in Appendix~\ref{sec:appendixA}.

To drive the turbulence, we employ a Langevin antenna \citep{TenBarge_2014}, which injects an external large-scale current into the system. The antenna drives the wavenumbers $k_{\rm ant}=\{(2\pi/L)m_x,(2\pi/L)m_y\}$, with $\{m_x,m_y\}=\{0,\pm1\},\{\pm1,0\},\{\pm1,\pm1\},\{\pm1,\mp1\}$. The antenna frequency is chosen to be slightly off-resonant with respect to the lowest Alfv\'en frequency of the system, $\omega_{\rm ant}=0.9(2\pi v_{\rm A}/L)$, where $v_{\rm A}=c\sqrt{\sigma_{0,i}/(\sigma_{0,i}+1)}$ is the Alfv\'en speed estimated from the initial ion magnetization, $\sigma_{0,i}=B_0^2/(4\pi n_i m_i c^2)$. The antenna amplitude is chosen such that $\delta B/B_0\approx1$ at the beginning of the simulation.

To balance the continuous injection of energy at large scales, we employ the ``leaky-box'' approach \citep{Gorbunov_2025}. Specifically, we track the displacement of each particle from its initial position, $\Delta\bb{r}=\{\Delta x,\Delta y\}$. A particle is considered to have ``escaped'' the simulation box once $\max(|\Delta x|,|\Delta y|)>l_{\rm esc}$, where the escape distance is defined as a fraction of the box size, $l_{\rm esc}=L/2$. Upon escape, the particle's velocity is resampled from the initial velocity distribution function, and its displacement is reset to zero. This procedure provides a natural energy sink within the closed periodic simulation domain, thereby mimicking the diffusive escape of high-energy particles from the acceleration region.

All simulations are constructed in such a way as to satisfy the energy scale hierarchy in Eq.~\eqref{eq:scaling}. For all runs, we fix the scale separation $\psi=\gamma_{\rm max}/\sigma_{0,e}=10$, which is of the same order of magnitude as estimated for a real system in Eq.~\eqref{eq:gm_max_to_sigma}. The ratio in Eq.~\eqref{eq:gm_rad_to_gm_max} requires an enormous scale separation that is unachievable with current computational resources. To study how a reduced scale separation $\gamma_{\rm rad}/\gamma_{\rm max}$ affects the photon spectra, we perform two simulations with $\sigma_{0,e}=30$ and electron Hillas Lorentz factors $\gamma_{e,{\rm Hillas}}=1.4\times10^4$ and $5.6\times10^4$. For these two runs, Eq.~\ref{eq:gamma_rad} gives $\gamma_{\rm rad}/\gamma_{\rm max}\approx 21$ and $43$, respectively. The corresponding values of $\gamma_{e,{\rm Hillas}}/\gamma_{\rm rad}$ are approximately $2$ and $4$. We also perform a simulation with $\sigma_{0,i}=1$ and $\gamma_{\rm rad}/\gamma_{\rm max}=21$, for which $\gamma_{e,{\rm Hillas}}/\gamma_{\rm rad}=7$.

All simulations are resolved with 2 cells per cold electron skin depth, $d_{0,e}=2\Delta x$. The particles are initialized with momenta drawn from a Maxwell-J\"uttner distribution. The species' dimensionless temperatures are set equal, $\theta_{0,i}=T_{0,i}/(m_ic^2)=T_{0,e}/(m_ec^2)=\theta_{0,e}$. This sets the electron temperature to be significantly lower than the ion temperature, $T_{0,e}=(m_e/m_i)T_{0,i}$. The lower temperature allows us to study the photon spectra for particles with Lorentz factors $\gamma_{\rm th}=3/2\theta_{0,e}+1<\gamma<\sigma_e$ without introducing a low-energy bias due to our prescription of the thermal distribution.

The ion temperature is set to $\theta_{0,i}=\sigma_{0,i}(\sigma_{0,i}+2)/(3\sigma_{0,i}+3)$, obtained by balancing the energy loss due to particle escape and energy injection at large scales  \citep{Gorbunov_2025}. The varying simulation parameters are summarized in Table \ref{tab:sim_params}. All simulations are evolved for $8(L/v_{\rm A})$ Alfv\'en-crossing times.

\begin{table}[b]
    \centering
    \begin{tabular}{c|c|c|c|c|c|c}
    \hline
        & $N_x\times N_y$ & $L/d_{0,i}$  & $\sigma_{0,i}$ & $\gamma_{\rm max}$ & $\gamma_{\rm rad}$ & $\gamma_{\rm Hillas}$ \\
        \hline
        ${\rm I}$& $10240^2$ & 512 &0.3 & 300 & 6486 & 14021\\
         ${\rm II}$ & $40960^2$ & 2048 &0.3& 300 & 12961 & 56090\\
         ${\rm III}$& $60000^2$ & 3000 &1 & 1000 & 21213 & 150000\\
    \hline
    \end{tabular}
    \caption{Simulation parameters for runs presented here.}
    \label{tab:sim_params}
\end{table}

\section{Results} \label{sec:results}
\subsection{Steady-state properties of turbulence}
\begin{figure}[h]
    \centering
\includegraphics[width=0.9\linewidth]{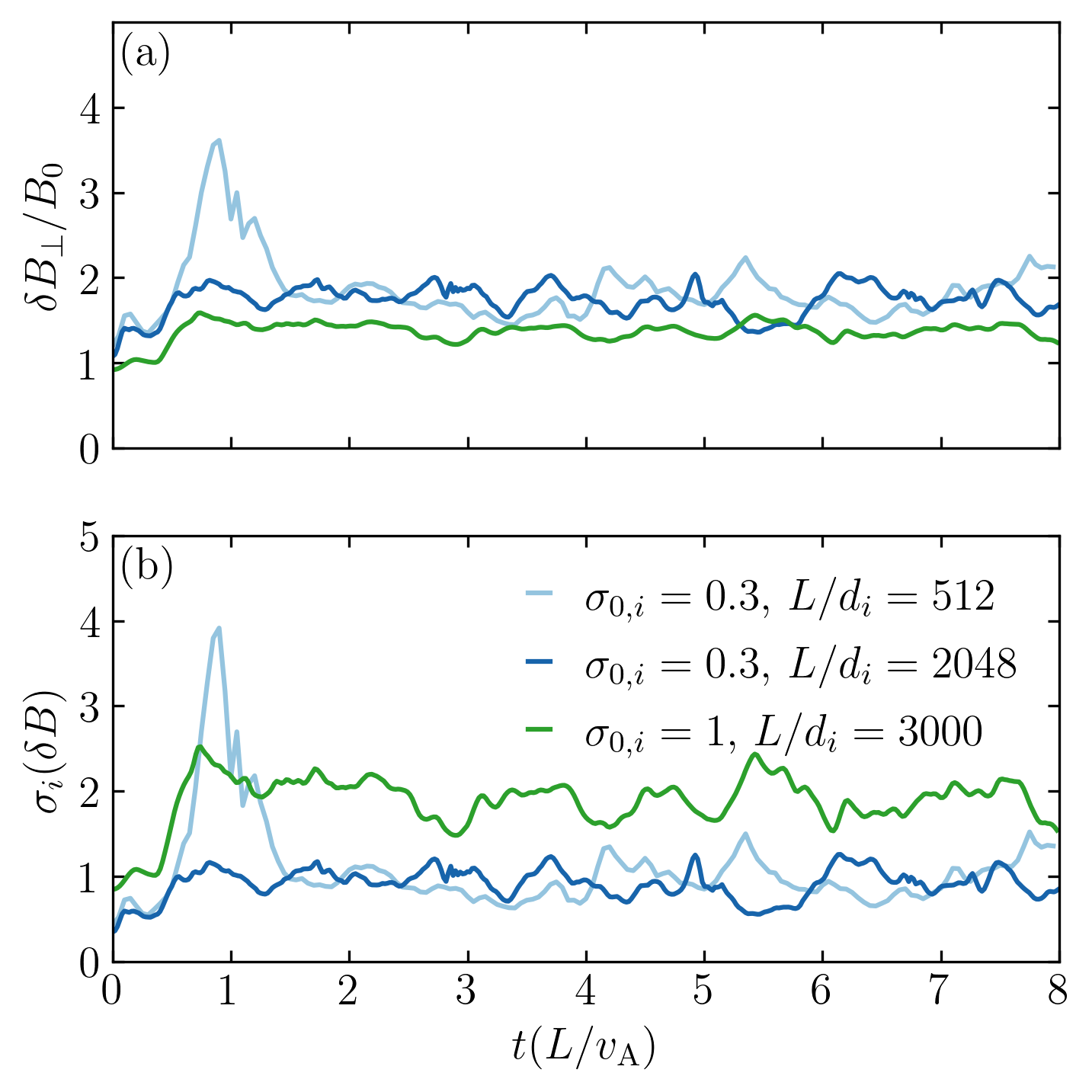}
    \caption{Temporal evolution of box-averaged quantities. (a) Root-mean-square deviation of the in-plane magnetic field normalized by the background magnetic field amplitude $\delta B_{\perp}/B_0$ and (b) in-plane magnetization $\sigma_i = (\delta B_{\perp})^2/(4\pi n_i m_i c^2)$ for different runs, indicated by different line colors. Both quantities oscillate around slightly larger values in the steady-state as compared to the initial ones.} 
    \label{fig:sim_t_evol}
\end{figure}

The large-scale perturbations evolve into a fully developed, statistically steady state by $t\simeq1.75 L/v_{\rm A}$, as indicated by the time evolution of the box-averaged in-plane magnetic field perturbation, $\delta B_\perp = (B_x^2+B_y^2)^{1/2}$, and the corresponding ion magnetization, $\sigma_i(\delta B_\perp) = \delta B_\perp^2/(4\pi n_i m_i c^2)$, shown in Fig.~\ref{fig:sim_t_evol}. Both quantities increase slightly relative to their initial values. In the steady state, the magnetic field perturbation fluctuates around $\delta B_\perp/B_0\simeq2$, while the magnetization settles near $\sigma_i\simeq1$ for the runs with $\sigma_{0,i}=0.3$ and $\sigma_i\simeq2$ for the run with $\sigma_{0,i}=1$. We use these measured steady-state magnetizations to normalize the energy scales in the subsequent analysis.

\begin{figure}[h]
    \centering
\includegraphics[width=0.9\linewidth]{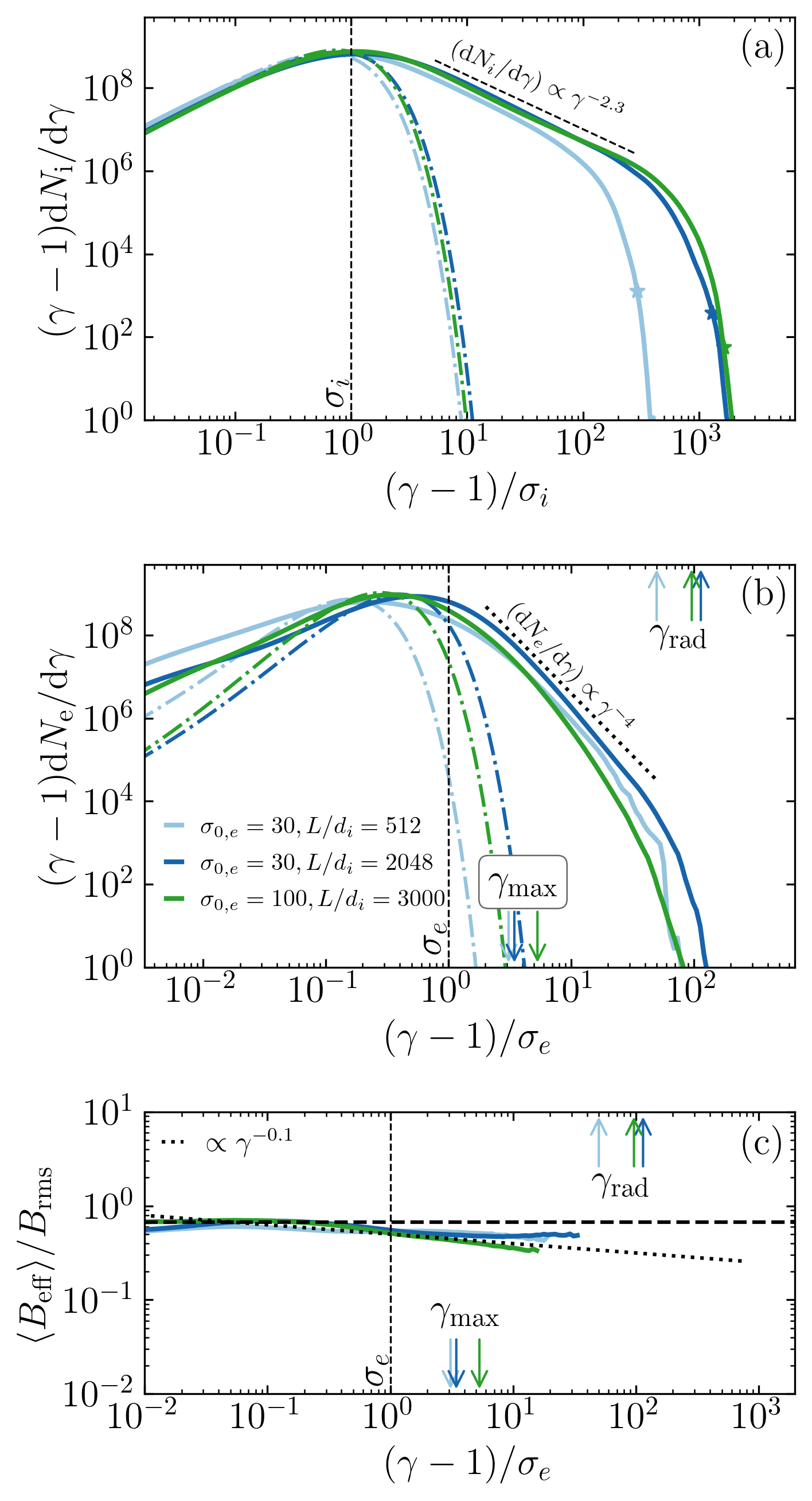}
    \caption{Steady-state particle distributions. The light blue color denotes data from the case with $\sigma_e=30,~L/d_{0,i}=512$ simulation, dark blue to $\sigma_e=30,~L/d_{0,i}=2048$, and green to $\sigma_e=100$. (a) Ion distribution function. The vertical line shows $\gamma-1=\sigma_i$ energies. The dot-dash lines show fits of the low-energy part of the distributions by Maxwell-J\"uttner distribution. The star symbols denote Hillas limits. The power-law ${\rm d}N_i/\rm{d}\gamma \propto \gamma^{-2.3}$ is shown for reference with dashed line. (b) Electron distribution functions. Dash-dotted lines show the fitted Maxwell--J\"uttner distributions. Arrows mark $\gamma_{\rm max}$ and $\gamma_{\rm rad}$ for each run, colored to match the corresponding spectrum. (c) $\langle B_{\rm eff}\rangle/B_{\rm rms}$, showing that the radiative efficiency does not drop significantly with Lorentz factor of electrons.  A significant number of electrons can reach Lorentz factors of $\gamma_{\rm rad}$.}
    \label{fig:sim_spectra}
\end{figure}
We now examine the steady-state particle distributions shown in Fig.~\ref{fig:sim_spectra}, averaged over $6L/v_{\rm A}\le t\le8L/v_{\rm A}$. The light and dark blue curves correspond to simulations with $\sigma_{0,i}=0.3$ with $L/d_{0,i}=512$ and $L/d_{0,i}=2048$, repectively. The green line corresponds to $\sigma_{0,i}=1$. The ion and electron distribution functions, $f_{i,e}(\gamma)={\rm d}N_{i,e}/{\rm d}\log(\gamma-1)$, are plotted as functions of $(\gamma-1)/\sigma_{i,e}$.

The ion distributions in Fig.~\ref{fig:sim_spectra}(a) develop pronounced nonthermal tails at high energies, characterized by a power law, ${\rm d}N_i/{\rm d}\gamma\propto\gamma^{-2.3}$, indicated by the dashed black line. This spectrum is harder than those reported in simulations with comparable parameters \citep{Gorbunov_2025}, likely owing to the stronger relative magnetic field perturbations, $\delta B_{\perp}/B_0>1$ in our simulations. Stochastic acceleration drives ions to energies approaching the Hillas limit, indicated by the star symbols in Fig.~\ref{fig:sim_spectra}(a). At low energies, the ion distributions are well described by a Maxwell--J\"uttner distribution. We demonstrate this by fitting the portion of each distribution below its peak with $f_{\rm MJ}(\gamma,\theta)$, as shown by the dash-dotted lines.

The electron distributions in Fig.~\ref{fig:sim_spectra}(b) also develop broad power-law tails, extending over nearly two decades in energy beyond $\gamma-1\simeq\sigma_e$. Synchrotron cooling steepens the electron spectrum relative to that of the ions, yielding a power-law index of $p\simeq4$. A significant fraction of the nonthermal electrons reach Lorentz factors above $\gamma_{\rm max}$ (marked by arrows), exceeding the upper bound implied by the energy scaling in Eq.~\eqref{eq:scaling}. Electrons can even reach the synchrotron burn-off limit, $\gamma_{\rm rad}$ (also marked by arrows). In Appendix \ref{sec:appendixA}, we demonstrate that a similar picture is observed in 3D simulations, albeit with a limited scale separation. 

Synchrotron losses depend on the electron pitch angle, so a distribution in which high-energy electrons move preferentially along the local magnetic field could radiate less than assumed in Eq.~\eqref{eq:gamma_max}, allowing electrons to exceed $\gamma_{\rm max}$ (see Sec.~\ref{sec:energy_scales}). To quantify this effect, we compute for each electron the effective magnetic field, $B_{\rm eff}$, defined through the total radiated power, $P_{\rm rad}=(\sigma_{\rm T}c/4\pi)\,\gamma^2B_{\rm eff}^2$ \citep{Landau_1971}, where
\begin{equation}
    B_{\rm eff}^2 = \left(\bb{E}+\frac{\bb{v}}{c}\times\bb{B}\right)^2 - \frac{\left(\bb{v}\cdot \bb{E}\right)^2}{c^2}. \label{eq:B_eff}
\end{equation}
In the absence of electric fields, Eq.~\eqref{eq:B_eff} reduces to $B_{\rm eff}=(v/c)\,B\sin\alpha$, where $\alpha$ is the particle pitch angle, so that $B_{\rm eff}$ directly measures the alignment of the particle momentum with the local magnetic field. Figure~\ref{fig:sim_spectra}(c) shows $\langle B_{\rm eff}\rangle/B_{\rm rms}$ as a function of $\gamma$, where the average is taken over all electrons in a given Lorentz-factor bin and $B_{\rm rms}$ is the root-mean-square value of the total magnetic field; bins containing fewer than 100 particles are omitted. In all runs, $\langle B_{\rm eff}\rangle/B_{\rm rms}$ depends only weakly on $\gamma$, decreasing approximately as $\gamma^{-0.1}$ (dotted line) and deviating only slightly from the black dashed horizontal line, implying that the high-energy electrons are not strongly aligned with the local magnetic field, and their radiative losses are only weakly suppressed. Because high-energy particles are radiating almost as efficiently, electrons can exceed $\gamma_{\rm max}$ only if their acceleration rate, $\nu_{\rm acc}$, exceeds their cooling rate, $\nu_{\rm cool}=1/t_{\rm cool}(\gamma)$, which requires acceleration substantially faster than the mean rate given by Eq.~\eqref{eq:t_acc}. As we show in the next subsection, the intermittent nature of the turbulence produces such rapid acceleration episodes.

\subsection{Particle acceleration in synchrotron-cooled turbulence}
\begin{figure}[htb!]
    \centering\includegraphics[width=0.9\linewidth]{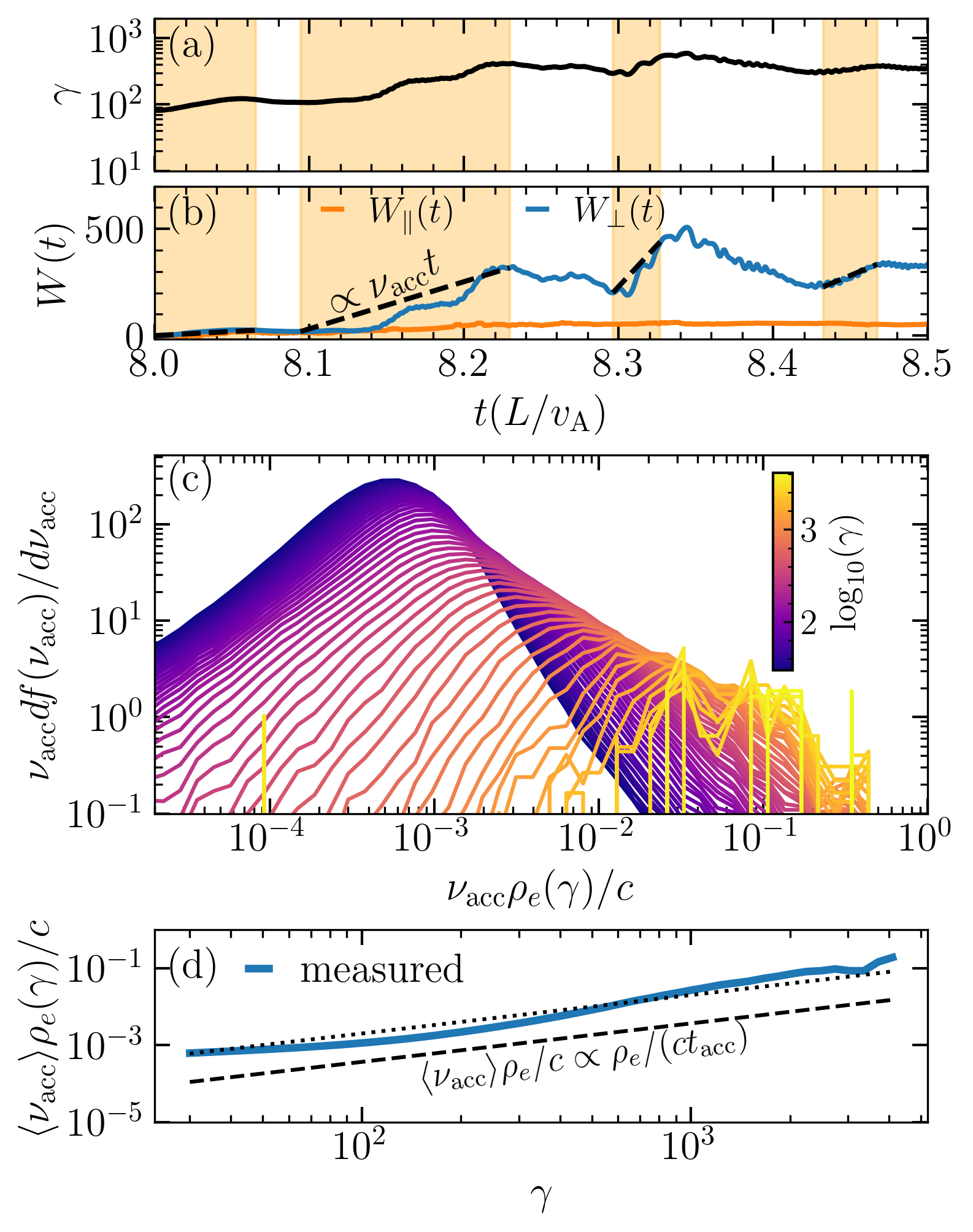}
    \caption{Particle acceleration rate distribution. (a) Evolution of a random particle's Lorentz factor over time. The detected acceleration events are in shaded regions of the panel. (b) Work done by parallel ($\Delta W_\parallel$, orange line) and perpendicular ($\Delta W_\perp$, blue line) electric fields on a particle. The black dashed lines are $\propto \nu_{\rm acc}t$, showing the adopted definition of acceleration rate. (c) The histogram of acceleration rates sampled at different $\gamma$ bins, with lighter color denoting higher Lorentz factor. The $x$-axis is normalized by the respective Bohm's rate $c/\rho_e(\gamma)$. (d) The mean acceleration rate normalized by Bohm's rate as a function of Lorentz factor, obtained from the simulation (blue solid line), and from theoretical estimates (dashed black line). The dotted line shows linear fit of the measured acceleration rate. A significant number of acceleration events occur at the rate faster than the mean, allowing for electrons to reach Lorentz factors up to $\gamma_{\rm rad}$. }
    \label{fig:acc_stat}
\end{figure}

\begin{figure*}[tb]
    \centering
    \includegraphics[width=1\textwidth]{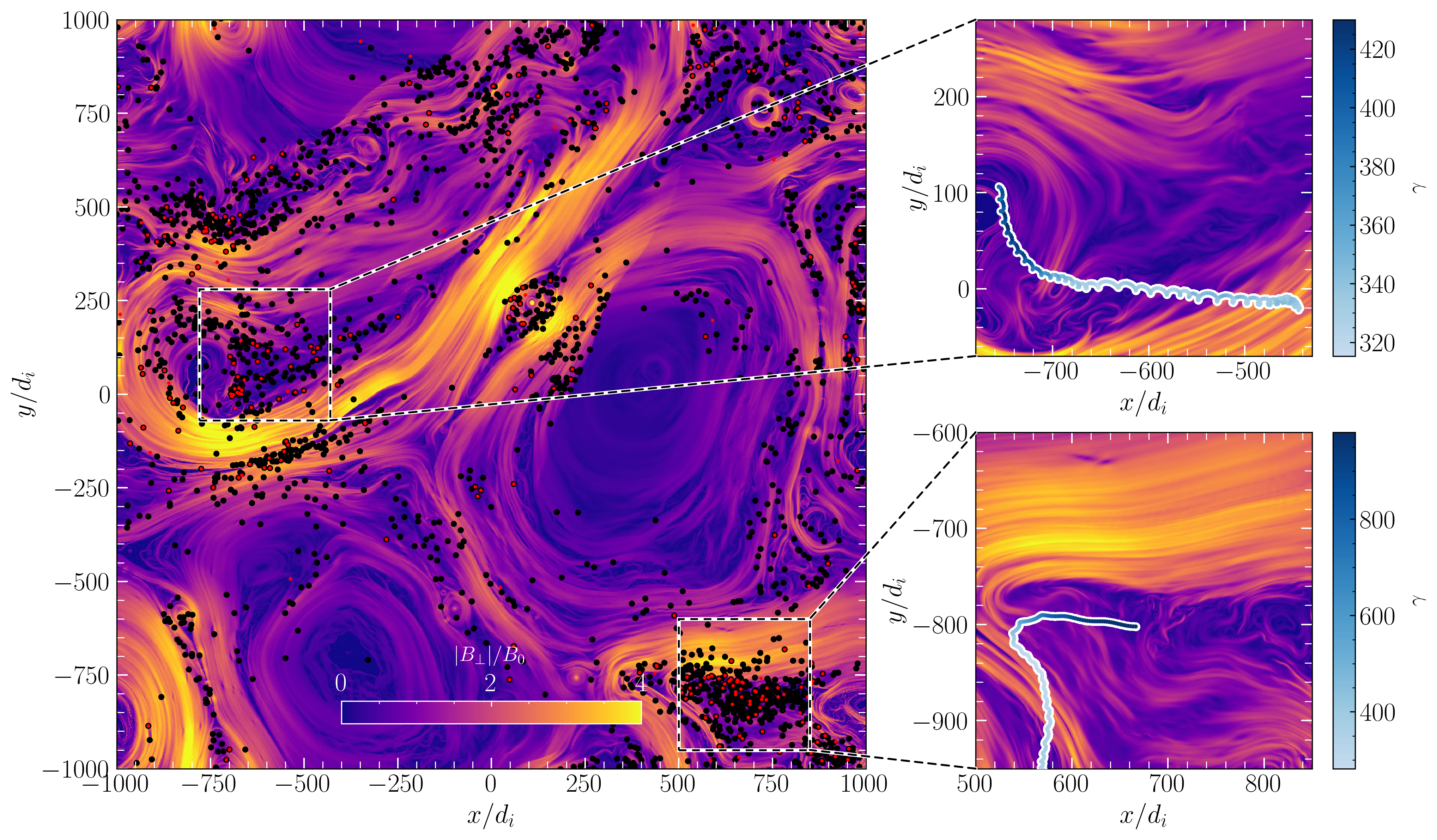}
    \caption{In-plane magnetic field normalized by the guide field $B_\perp/B_0$. The black dots show particles with $\gamma>\gamma_{\rm max}$. The red dots show particles which were accelerating during the snapshot, taken at $t=8.45(L/v_{\rm A})$. Zoom-in plots demonstrate the $B_\perp$ structure in the regions with most of the high-energy particles. Representative particle trajectories, colored by the value of their Lorentz factor, are also shown on zoom-ins. The majority of energetic electrons are located in the regions of the low magnetic fields, permeated by magnetic field structures.}
    \label{fig:2d_fig}
\end{figure*}
 To measure particle acceleration rates directly, we extend our $\sigma_i=0.3,~L/d_{0,i}=2048$ simulation by an additional $0.5(L/v_{\rm A})$, with an output cadence of $0.0012(L/v_{\rm A})$ to resolve the fastest acceleration events. During this interval, we track the velocities, energies, and positions of approximately $4\times10^5$ particles. We also compute the cumulative work done by the electric fields parallel and perpendicular to the local magnetic field, $\bb{E}_\parallel$ and $\bb{E}_\perp$, respectively, as $W_{\parallel,\perp}(t)=e\int_{8L/v_{\rm A}}^t \bb{E}_{\parallel,\perp}\cdot\bb{v}\,{\rm d}t'$, where $\bb{v}$ is the particle three-velocity.

We describe our procedure for measuring acceleration rates below and illustrate it in Fig.~\ref{fig:acc_stat}(a,b) for a randomly selected particle. First, we smooth each particle's Lorentz factor using a sliding-window average with a window duration of approximately $\Delta t_{\rm window}=\rho_e(\sigma_e)/c$ to suppress high-frequency energy oscillations associated with $\bb{E}\times\bb{B}$ drift \citep{Wong_2020,Comisso_2019,Gorbunov_2025}. The resulting evolution, $\gamma(t)$, is shown by the black curve in Fig.~\ref{fig:acc_stat}(a). We then identify intervals $\Delta t_{\rm acc}=t_{\rm end}-t_{\rm start}$ over which the particle gains energy despite radiative cooling. These intervals are highlighted in yellow in Fig.~\ref{fig:acc_stat}(a,b). For each interval, we calculate the work done by the ideal electric field, $\Delta W_\perp=W_\perp(t_{\rm end})-W_\perp(t_{\rm start})$, and estimate the acceleration rate as $\nu_{\rm acc}=\Delta W_\perp/[\Delta t_{\rm acc}\gamma(t_{\rm end})m_e c^2]$. Finally, we bin the rates for all tracked particles by the Lorentz factor, $\gamma_{\rm end}=\gamma(t_{\rm end})$, reached at the end of each acceleration episode.

The distributions of acceleration rates for different $\gamma_{\rm end}$ are shown in Fig.~\ref{fig:acc_stat}(c). At each energy, the distributions exhibit broad tails extending to high rates, $\nu_{\rm acc}\lesssim c/\rho(\gamma)$. Turbulence can therefore accelerate some electrons within only a few gyration periods, allowing their acceleration rates to compete with radiative cooling near $\gamma=\gamma_{\rm rad}$. These particles can thus rapidly reach energies $E\lesssim\gamma_{\rm rad}m_ec^2$. The results of \citet{Lemoine_2025} suggest that acceleration can occur on timescales as short as a single gyroperiod. Despite our high output cadence, we do not resolve such rapid acceleration, possibly because of the temporal filtering applied to the data and the finite output frequency.    

To examine candidate sites for particle acceleration in radiative turbulence, we plot the in-plane magnetic field strength, $B_\perp=(B_x^2+B_y^2)^{1/2}$, in Fig.~\ref{fig:2d_fig}. In the left panel, black dots mark the positions of electrons with energies $E\ge(\gamma_{\rm max}-1)m_ec^2$, while red dots identify the subset undergoing acceleration at the time of the snapshot ($t\approx8.45 L/v_{\rm A}$). These particles are found almost exclusively in regions of weak magnetic field threaded by highly turbulent regions, as illustrated by the zoomed-in views. Within the framework of generalized Fermi acceleration \citep{Lemoine_2019}, particles gain energy primarily through curvature and mirror acceleration \citep{Bresci_2022}. Regions favorable to these mechanisms tend to coincide with weak in-plane magnetic fields \citep{Lemoine_2021}. Curvature acceleration is often considered the dominant mechanism in strong turbulence, where $\delta B/B_0\ge1$, with curvature amplitudes scaling as $\kappa\propto\delta B^{-2}$ \citep{Kempski_2023, Sebastian_2025}. Because the cooling rate scales with the square of the magnetic field strength, weak-field regions may be particularly favorable sites for electron acceleration in radiative turbulence, combining conditions conducive to acceleration with reduced radiative losses. The zoomed-in views in Fig.~\ref{fig:2d_fig} also show the trajectories of two randomly selected particles undergoing acceleration at the time of the snapshot, with colors indicating their Lorentz factors. Both particles begin to gain energy as they enter weak-field regions containing a high density of intermittent structures. Since the primary goal of this work is to develop a model for flares powered by turbulence in flux tubes, we defer a detailed identification of the underlying acceleration mechanisms to a dedicated study. 

\subsection{Model for synchrotron spectra for Sgr~A* flares}
\begin{figure}[bt]
    \centering
\includegraphics[width=0.9\linewidth]{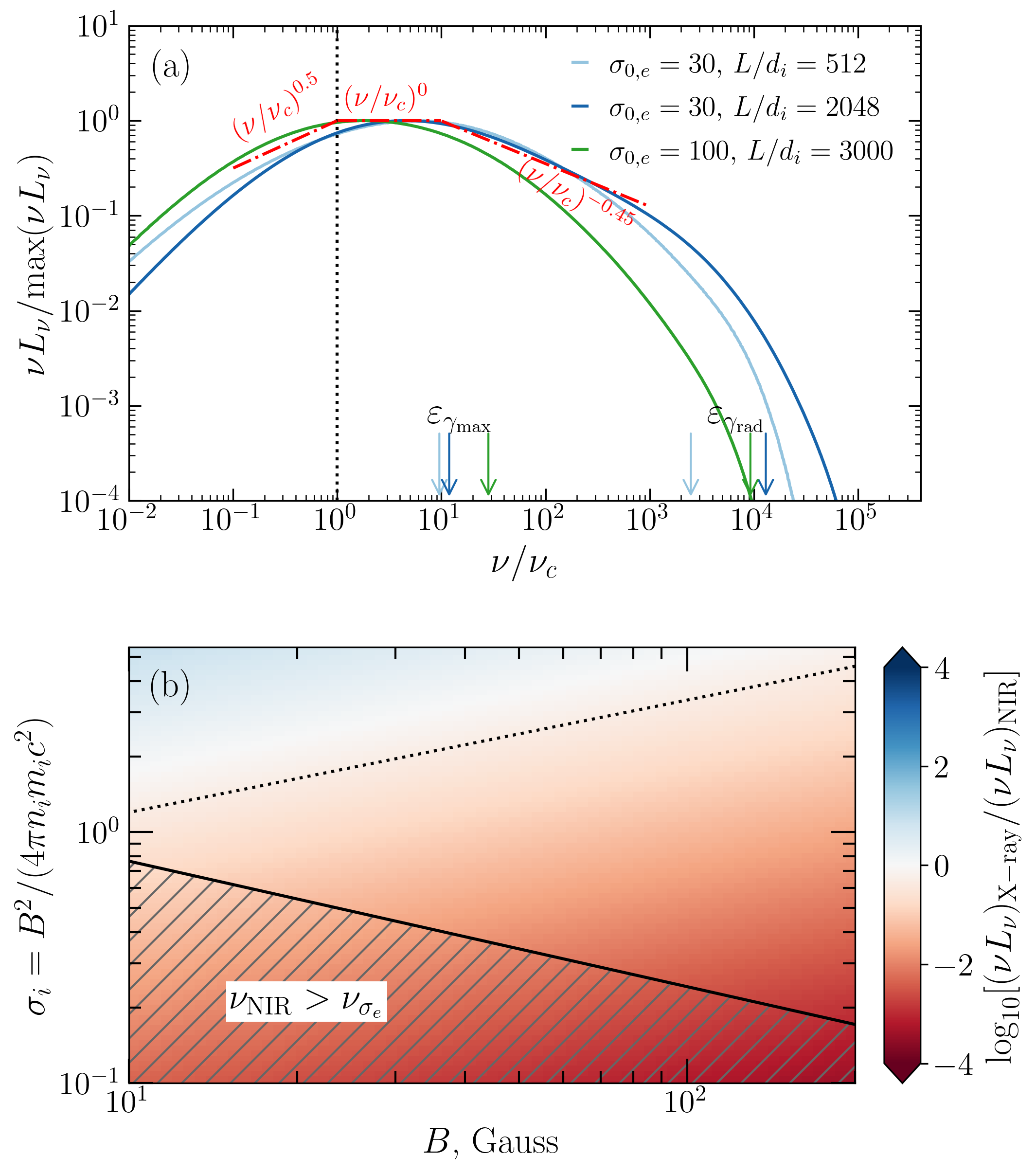}
    \caption{Model for the Sgr A* flares. (a) Photon spectra obtained from the simulations. The black dashed lines show photons emitted by electrons with energies $E = \sigma_em_ec^2$. Arrows mark frequencies of photons emitted by electrons with Lorentz factors $\gamma_{\rm max}$ and $\gamma_{\rm rad}$. Red dashed-dotted lines show the proposed model photon spectra. (b) Ratio between X-ray and NIR luminosities $(\nu L_\nu)_{\rm X-ray}/(\nu L_\nu)_{\rm NIR}$ as a function of $(\sigma_i,B)$. The region where $\nu_{\rm NIR}>\nu_{\sigma_e}$ is hatched, and is not captured with the proposed model. The dotted line sets the strength of the magnetic field and magnetization for the flare reported in \citet{gravity_2021}. The turbulent model of Sgr A* flares can be used to constrain $\sigma_i$ and $B$ from the ratio $(\nu L_\nu)_{\rm X-ray}/(\nu L_\nu)_{\rm NIR}$ (Eq.~\eqref{eq:luminosity_ratio}).}
    \label{fig:phot_spectra}
\end{figure}
Given the effective magnetic field $B_{\rm eff}$ experienced by each particle, we compute the synchrotron spectra by summing the individual contributions over the steady-state electron distribution \citep[e.g.,][]{Chernoglazov_2023}. Figure~\ref{fig:phot_spectra}(a) shows the resulting spectra as a function of photon energy normalized to $\varepsilon_{\sigma_e}$, the characteristic energy of photons emitted by an electron with $\gamma_e = \sigma_e$. We propose the following simple model for the photon spectrum, shown by the red dashed-dotted lines in Fig.~\ref{fig:phot_spectra}(a):
\begin{equation}
  \varepsilon^2\frac{{\rm d}N}{{\rm d}\varepsilon} =
    \begin{cases}
      A \left(\dfrac{\varepsilon}{\varepsilon_{\sigma_e}}\right)^{0.5}, & \varepsilon\le\varepsilon_{\sigma_e},\\[6pt]
      A, & \varepsilon_{\sigma_e}<\varepsilon\le\varepsilon_{\gamma_{\rm max}},\\[6pt]
      A\left(\dfrac{\varepsilon}{\varepsilon_{\gamma_{\rm max}}}\right)^{-0.45}, & \varepsilon>\varepsilon_{\gamma_{\rm max}},
    \end{cases}
    \label{eq:phot_model}
\end{equation}
where $\varepsilon_{\gamma_{\rm max}}$ is the characteristic energy of photons emitted by electrons with $\gamma_e=\gamma_{\rm max}$, and $A$ is a normalization constant chosen to match the observations. We note that the high-energy index of $-0.45$ was chosen to best match the $\sigma_{0,i}=0.3$, $L/d_{0,i}=2048$ simulation and likely depends on the plasma magnetization; we defer a study of this dependence to future work. 

We use this model to estimate the ratio between the X-ray and near-infrared (NIR) spectral luminosities, $L_\nu^{\rm X\text{-}ray}$ and $L_\nu^{\rm NIR}$, for different ion magnetizations $\sigma_i$ and magnetic field strengths $B$. Combining Eqs.~\eqref{eq:gm_max_scaling} and~\eqref{eq:gm_xray}, the ratio between the X-ray photon energy $\varepsilon_{\rm X\text{-}ray}$ and $\varepsilon_{\gamma_{\rm max}}$ is
\begin{equation}
    \frac{\varepsilon_{\rm X\text{-}ray}}{\varepsilon_{\gamma_{\rm max}}}\approx 2\times10^3 \left(\frac{\varepsilon_{\rm X\text{-}ray}}{1~{\rm keV}}\right) \left(\frac{B}{30~{\rm G}}\right)^{3}\left(\frac{\sigma_i}{0.5}\right)^{-2}\left(\frac{L}{5\,r_g}\right)^{2}.
\end{equation}
Since $\sigma_i\sim1$ in the flux tubes, this ratio exceeds unity, and we therefore assume $\varepsilon_{\gamma_{\rm max}}<\varepsilon_{\rm X\text{-}ray}$, i.e., the X-ray band lies on the high-energy power-law segment of Eq.~\eqref{eq:phot_model}. Similarly, the ratio between $\varepsilon_{\sigma_e}$ and the NIR photon energy $\varepsilon_{\rm NIR}$ is
\begin{equation}
    \frac{\varepsilon_{\sigma_e}}{\varepsilon_{\rm NIR}} \approx 1.3\left(\frac{\varepsilon_{\rm NIR}}{0.1~{\rm eV}}\right)^{-1}\left(\frac{\sigma_i}{0.5}\right)^{2}\left(\frac{B}{30~{\rm G}}\right).
\end{equation}
Because this ratio depends sensitively on the ion magnetization, we restrict ourselves to parameters for which $\varepsilon_{\sigma_e}>\varepsilon_{\rm NIR}$ when comparing luminosities, so that the NIR band lies on the low-energy segment of Eq.~\eqref{eq:phot_model}. Using Eqs.~\eqref{eq:sigma},~\eqref{eq:gm_max_to_sigma},~\eqref{eq:gm_xray}, and~\eqref{eq:phot_model} together with $\varepsilon_{\rm X\text{-}ray}/\varepsilon_{\rm NIR}\approx10^4$, the ratio of the X-ray to NIR luminosities is
\begin{equation}
\begin{split}
    \frac{(\nu L_\nu)_{\rm X-ray}}{(\nu L_\nu)_{\rm NIR}} \approx\ & 0.04\left(\frac{L}{5\,r_g}\right)^{-0.9}\left(\frac{\varepsilon_{\rm X\text{-}ray}}{1~{\rm keV}}\right)^{-0.95}\\
    &\times\left(\frac{B}{30~{\rm G}}\right)^{-0.85}\left(\frac{\sigma_i}{0.5}\right)^{1.9}.
\end{split}
\label{eq:luminosity_ratio}
\end{equation}

This ratio is shown as a function of $\sigma_i$ and $B$ in Fig.~\ref{fig:phot_spectra}(b), where the hatched lower-left region marks the parameters for which $\varepsilon_{\rm NIR}>\varepsilon_{\sigma_e}$. Adopting the mean observed ratio $(\nu L_\nu)_{\rm X-ray}/(\nu L_\nu)_{\rm NIR}\approx0.5$ from the SED of \citet{gravity_2021}, Eq.~\eqref{eq:luminosity_ratio} implies that flares with this ratio require
\begin{equation}
    \sigma_i \approx 2\left(\frac{B}{30~{\rm G}}\right)^{0.45},
\end{equation}
shown by the black dotted line in Fig.~\ref{fig:phot_spectra}(b).

\section{Conclusions}
In this work, we demonstrated that large-amplitude turbulence can effectively accelerate electrons to both IR and X-ray emitting energies in the flux tubes of Sgr A*. Using GRMHD simulations from B.~Seefeldt-Gail et al. (in prep.), we have tracked the orbital evolution of several flux tubes. We show that the boundaries of flux tubes can sustain large-amplitude turbulence $\delta B/B_0\approx1$, while also maintaining large magnetization values of $\sigma_i\sim0.1-10$. We established the radiative turbulence regime under these conditions, characterized by the energy-scale hierarchy \eqref{eq:scaling}. We have demonstrated that the particles can get accelerated with an acceleration rate significantly exceeding the mean, allowing them to gain energy on a timescale shorter than the radiative cooling time. This allows particles to reach Lorentz factors as large as synchrotron burn-off limit, without significant loss of radiative efficiency. These results have direct implications for emission from Sgr~A* hot spots, where turbulence can accelerate electrons to X-ray-emitting energies. We developed a simple synchrotron emission model to connect our simulation results to flare observations. By applying this model to the flare analyzed by \citet{gravity_2021} and adopting a fiducial magnetic field strength of $30\,{\rm G}$, we infer an ion magnetization of $\sigma_i\approx2$.

A limitation of our model is that it does not infer the dependence of the X-ray spectral index on the flux tube magnetization. We defer quantifying this dependence to future work. Another open question concerns the relative timing of the IR and X-ray emission. Some observations indicate nearly simultaneous flares \citep{Boyce_2019}, while others suggest that X-rays lead the NIR by several minutes \citep{Eckart_2006,Yusef-Zadeh_2006}, or vice versa \citep{Yusef-Zadeh_2012}. Measuring these delays could help distinguish reconnection-powered flares (see our companion paper, Sanchez-Maes et al., in prep) from those powered by turbulence. In highly magnetized plasma, reconnection can rapidly accelerate a substantial fraction of particles to X-ray-emitting energies. As these particles cool to NIR-emitting energies over several minutes, they could produce an X-ray flare followed by NIR emission. Reconnection-driven decaying turbulence could also contribute to the subsequent NIR emission, but this scenario requires a separate study. Our turbulence scenario can most naturally explain flares in which the onset of NIR emission precedes or coincides with the X-rays. In turbulence with $\delta B/B_0 \lesssim 0.1$ \citep[e.g.,][]{Vega_2024}, we expect the strong guide field to suppress electron acceleration to X-ray-emitting energies, leading to IR-only flares.

Our framework of particle acceleration in radiative plasma turbulence can be applied to a variety of systems, such as pulsar wind nebulae \citep{Lemoine_2025} or blazar jets \citep{deJonge_2026}, which we will pursue in future work. 

\begin{acknowledgments}
E.A.G. would like to thank Luca Comisso, Daniel Gro\v{s}elj, Camille Granier, Rostom Mbarek, Martin Lemoine and Lorenzo Sironi for useful discussions. AP and SM thank Joe Michail, Darryl Haggard, Zach Sumners, Nicole Ford, and Sera Markoff for fruitful discussions during the ISSI workshop on Sgr A* flares.  This work was supported by the Simons Foundation (00001470, AP, HW, BR), and facilitated by Multimessenger Plasma Physics Center (MPPC, AP), NSF grant No. PHY-2629481. EG was partially supported by NSF Cyberinfrastructure for Sustained Scientific Innovation grant 2311800. SSM and AP were partially supported by NASA through ATP award 80NSSC24K1238, and by grant JWST-GO-07532.022-A, issued by the Space Telescope Science Institute, which is operated by the Association of Universities for Research in Astronomy, Inc., under NASA contract NAS 5-03127. AP additionally acknowledges support by an Alfred P. Sloan Fellowship, and a Packard Foundation Fellowship in Science and Engineering. B.R. acknowledges the support of the
Natural Sciences and Engineering Research Council of Canada (NSERC) funding reference numbers RGPIN-2023-04844 and ALLRP 592744, and by the Canadian Space Agency (23JWGO2A01). This research was supported in part by grant NSF PHY-2309135 to the Kavli Institute for Theoretical Physics (KITP). AMH was supported through the NASA Hubble Fellowship grant \#HF2-51555 awarded by the Space Telescope Science Institute, which is operated by the Association of Universities for Research in Astronomy, Inc., for NASA, under contract NAS5-26555. This research was supported by the International Space Science Institute (ISSI) in Bern through ISSI International Team project \#24-610, and we thank the ISSI team for their generous hospitality.

This research used resources of the Oak Ridge Leadership Computing Facility, which is a DOE Office of Science User Facility supported under Contract DE-AC05-00OR22725. We acknowledge LUMI-BE for awarding this project access to the LUMI supercomputer, owned by the EuroHPC Joint Undertaking, hosted by CSC (Finland) and the LUMI consortium through a LUMI-BE Regular Access call. LUMI-BE is joint effort from BELSPO (federal), SPW Économie, Emploi, Recherche (Wallonia), Department of Economy, Science \& Innovation (Flanders) and Innoviris (Brussels). The computational resources and services used in this work were partially provided by facilities supported by the VSC (Flemish Supercomputer
Center), funded by the Research Foundation Flanders (FWO) and the Flemish Government -- department EWI, and by SciNet, Compute Ontario and the
Digital Research Alliance of Canada (alliancecan.ca), compute allocation rrg-ripperda. ChatGPT was used to improve the clarity of the final text, and Claude Sonnet 5 was used to create multipanel figure layouts in Python.
\end{acknowledgments}

\appendix

\section{Electron acceleration in 3D turbulence} \label{sec:appendixA}

\begin{figure}[tb]
    \centering
\includegraphics[width=0.9\linewidth]{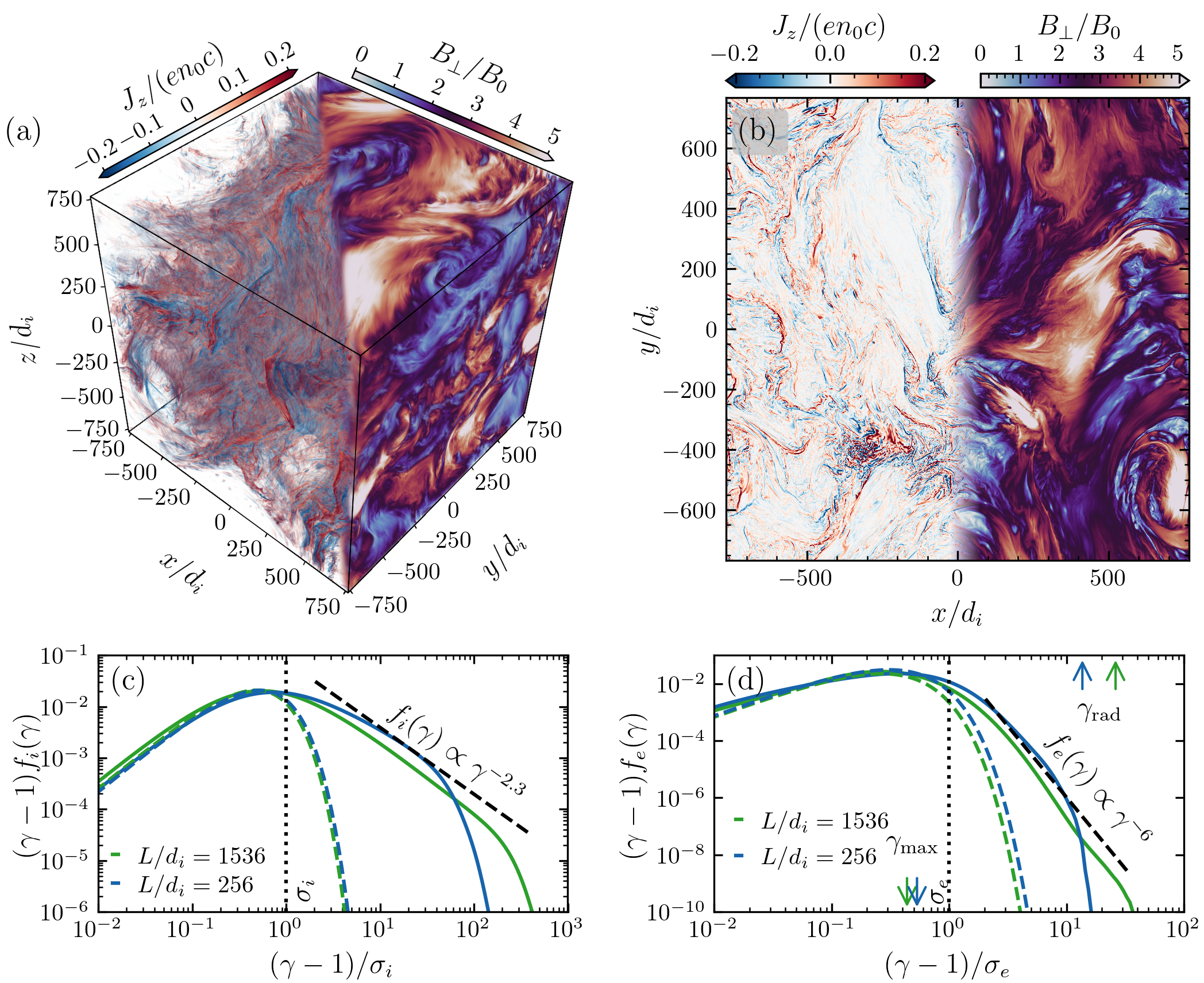}
    \caption{Results of three-dimensional turbulence runs. (a) Spatial distribution of $J_z$ (left side of the cube) and $B_\perp$ of the large simulation with $L/d_i=1536$. (b) Same, but 2D slice in $z=0$ plane. Ion (c) and electron (d) distributions of both runs, with Maxwell-J\"uttner distributions fitted on top of them (dashed lines). Consistent with 2D runs, the electrons accelerate to $\gamma_{\rm rad}$. However, significant simulation box size is required to observe prominent power-law distribution at $\gamma>\sigma_e$. }
    \label{fig:3D_6K}
\end{figure}
To test whether electrons can be accelerated up to $\gamma_{\rm rad}$ in three dimensions, we performed two 3D simulations. To reduce the computational cost, we adopt a reduced mass ratio, $m_i/m_e=16$. Both runs share the same initial ion magnetization, $\sigma_{0,i}=0.3$, $\psi=3$, and total duration, $t=7L/v_{\rm A}$. To assess the effect of limited scale separation, the runs differ only in box size, $L/d_{0,i}=\{256,1536\}$. In both runs, the cold electron skin depth is resolved with one cell, $d_{0,e}=\Delta x$, so that the hot electron skin depth, $d_e\approx\sqrt{\sigma_{0,e}}\,d_{0,e}\approx2.2\Delta x$, is resolved with about two cells. We verified with smaller 2D runs that this resolution does not alter the steady-state. The larger simulation comprises $N_x\times N_y\times N_z=6144^3$ cells; it was performed on 8192 nodes of the DOE Frontier supercomputer and required approximately four days of wall-clock time.

We chose the driving amplitude so as to reproduce the in-plane magnetic field fluctuations observed in the 2D runs, $\delta B_\perp/B_0\approx2$. In the steady state, the magnetization increases to $\sigma_i\approx1.8$ in the smaller run and $\sigma_i\approx2.05$ in the larger one. As a result, the energy scales no longer follow the hierarchy of Eq.~\eqref{eq:scaling}, but instead satisfy $\gamma_{\rm max}<\sigma_e<\gamma_{\rm rad}<\gamma_{e,\rm Hillas}$. Nevertheless, the main goal of these runs is to demonstrate that electrons can reach the synchrotron burn-off limit even in this regime.

The results are shown in Fig.~\ref{fig:3D_6K}. Panels (a) and (b) show the spatial distributions of the current density, $J_z$, and of the in-plane magnetic field amplitude, $B_\perp$. Panels (c) and (d) show the ion and electron distribution functions, $f_{i,e}(\gamma)=N_{i,e}^{-1}\,{\rm d}N_{i,e}/{\rm d}\gamma$, respectively. As in 2D, the ion distributions develop hard power-law tails, $f_i\propto\gamma^{-2.3}$. The smaller run ($L/d_{0,i}=256$) develops a slightly harder spectrum, which may indicate that it is not yet converged with respect to box size \citep{Zhdankin_2018}. The electron distributions extend to $\gamma_{\rm rad}$ in both runs; however, a prominent power-law tail at $\gamma>\sigma_e$ develops only in the larger run ($L/d_{0,i}=1536$). We defer a detailed study of the particle acceleration mechanisms in 3D, and of how the energy-scale hierarchy of Eq.~\eqref{eq:scaling} extends to 3D, to future work.    

\FloatBarrier
\bibliography{sample701}{}
\bibliographystyle{aasjournalv7}

\end{document}